\documentclass[aps,prl,twocolumn,superscriptaddress,amsmath,amssymb,floatfix,nobibnotes]{revtex4-2}
\usepackage[T1]{fontenc}
\usepackage{lmodern}
\usepackage{microtype}
\usepackage{graphicx}
\usepackage{booktabs}
\usepackage{float}
\usepackage{tikz}
\usepackage{bm}
\usepackage[hidelinks]{hyperref}

\newcommand{\Ceq}{\ensuremath{\mathrm{C}_{7\mathrm{eq}}}}
\newcommand{\Cax}{\ensuremath{\mathrm{C}_{7\mathrm{ax}}}}
\newcommand{\Cfive}{\ensuremath{\mathrm{C}_{5}}}
\newcommand{\DKL}{D_{\mathrm{KL}}}

\begin{document}

\title{Conformational Free Energies from Within-State Fluctuations}

\author{Eli Eydlin}
\affiliation{Wolfson Department of Chemical Engineering, Technion -- Israel Institute of Technology, Haifa, Israel}
\author{Zohar Ringel}
\affiliation{Racah Institute of Physics, The Hebrew University of Jerusalem, Jerusalem, Israel}
\affiliation{Perimeter Institute for Theoretical Physics, 31 Caroline Street North, Waterloo, Ontario N2L 2Y5, Canada}
\author{Dan Mendels}
\email[Contact author: ]{danmendels@technion.ac.il}
\affiliation{Wolfson Department of Chemical Engineering, Technion -- Israel Institute of Technology, Haifa, Israel}

\begin{abstract}
Free energy differences between conformational states of a molecular system determine their equilibrium populations
and play a central role in governing the system's functional behavior. For states separated by high barriers, between
which transitions are rare, computing these differences remains challenging. Here, we present an approach for computing
free energy differences between states without sampling such transitions. Instead, the free energy of each state is
obtained from its mean energy and configurational entropy. The latter is estimated with a neural network that learns
the Kullback--Leibler divergence between the state's probability density and a tractable base density via the
Donsker--Varadhan representation, using only within-state samples. With exact expectation values, the resulting
entropy estimate provides an upper bound on the true entropy. We test the method on four systems: an ideal polymer
chain, the M\"uller--Brown potential, a coarse-grained self-interacting peptide, and alanine dipeptide in vacuum. In
all cases, the estimated free energy differences agree with reference values to within $0.2\,k_BT$.
\end{abstract}

\maketitle

The conformational states of a molecular system and their equilibrium populations govern its function, for example,
how a protein binds partners and catalyzes reactions~\cite{HenzlerWildman2007}. Quantifying the relative stability of
these states is therefore central to understanding and designing molecular systems. The population ratio of two
metastable states $A$ and $B$ is $P_B/P_A = \exp(-\Delta F/k_BT)$, where the Helmholtz free energy difference
$\Delta F = \Delta U - T\Delta S$ combines the differences in mean potential energy and configurational
entropy~\cite{Tuckerman2023}.

\begin{figure*}[!tb]
\centering
\includegraphics[width=\textwidth]{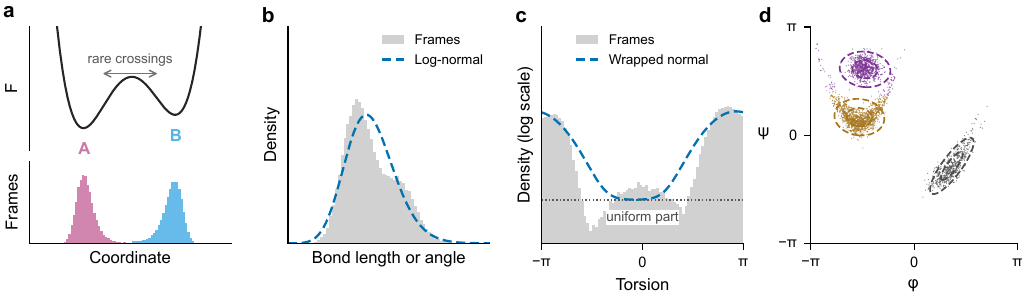}
\caption{Outline of the method. (a) Two states separated by a high barrier, each sampled on its own. The entropy of
each state is estimated from its frames through Eqs.~(\ref{eq:S}) and (\ref{eq:Sconf}), and $\Delta F$ follows from the
entropies and the mean energies. (b)--(d) Base density $q$ with histograms of simulation samples: (b) log-normal density
of a positive coordinate; (c) wrapped normal density with a 5\% uniform component for a torsion, on a logarithmic
scale; (d) one component per cluster of frames, shown by its contours.}
\label{fig:scheme}
\end{figure*}

The most direct computational approach to obtaining $\Delta F$ is to measure the relative populations of the states in
molecular dynamics (MD) simulations. When large barriers separate the states, convergence requires very long
simulations~\cite{Bernardi2015}. Most methods developed to accelerate this calculation still rely on sampling interbasin
transitions or on connecting the states through intermediate ensembles. These include collective-variable-based
methods~\cite{Torrie1977,Darve2001,Comer2015,Laio2002,Barducci2008,Bussi2020,Valsson2014,Invernizzi2020,Isralewitz2001},
replica exchange and other generalized-ensemble methods~\cite{Sugita1999,Liu2005,Wang2011,Bonomi2010,Invernizzi2020PRX},
and thermodynamic integration and free energy perturbation~\cite{Kirkwood1935,Zwanzig1954}. Their limitations include
the difficulty of selecting effective collective variables~\cite{Sidky2020,Mendels2018,Piccini2018,Mendels2018HLDA} or
suitable pathways connecting the states~\cite{Pohorille2010}, unfavorable scaling with system
size~\cite{Kofke2002,Earl2005}, and limited efficiency in overcoming certain types of barriers~\cite{Nymeyer2008,Huang2007}.

More recently, free energy differences have been obtained from independent simulations of individual states, without
sampling transitions between them~\cite{Ding2020,BenShimon2026}. Several of these approaches
combine normalizing flows, including Boltzmann generators~\cite{Noe2019,Klein2024}, with Bennett's acceptance
ratio~\cite{Bennett1976,Ding2021,Olehnovics2024} and require the potential energies of the configurations generated by the flows. Normalizing
flows also impose invertibility constraints on the neural network architecture, and their application to larger
molecular systems remains difficult.

An alternative is to obtain $\Delta F$ from $\Delta U$ and $\Delta S$. While the energy difference follows from simple
averages over within-state samples, estimating the configurational entropy difference remains
challenging~\cite{BenShimon2026}. Existing entropy estimation methods include mutual-information
expansions~\cite{Hnizdo2008}, pair-correlation
approximations~\cite{Nettleton1958,Baranyai1989} (also employed as
collective variables~\cite{Piaggi2017,Mendels2018AgI}),
two-phase thermodynamics~\cite{Lin2003,Lin2010}, lossless
compression~\cite{Avinery2019,Martiniani2019}, and correlation-based
entropy bounds~\cite{Sorkin2023}. Other approaches
learn the probability density of the state with autoregressive networks~\cite{Wu2019,Gelman2024} or stochastic
interpolants~\cite{Rauscher2026}. Limitations of these methods include increasing data requirements with
dimensionality~\cite{Hnizdo2008}, sensitivity to the representation and discretization of
configurations~\cite{Zu2020,Avinery2019}, and poor scaling with system size~\cite{BenShimon2026}.

Most closely related to the present work is the machine-learning iterative calculation of entropy
(MICE)~\cite{Nir2020,BenShimon2026}, which expresses the entropy in terms of subsystem entropies and mutual-information
corrections estimated through the Donsker--Varadhan representation~\cite{Donsker1975,Belghazi2018}. It reproduced the
melting temperatures of sodium and aluminum from independent simulations of the solid and the liquid. Its
implementation relies on translational symmetry and a voxel representation, and its extension to molecular
conformations is not straightforward~\cite{BenShimon2026}. Neural networks trained through the same representation of
the Kullback--Leibler (KL) divergence have also been used to estimate mutual information, identify relevant degrees of
freedom and infer entropy production~\cite{KochJanusz2018,Gokmen2021,Kim2020}.

Here we develop a related approach for the conformational states of molecules. We train a neural network through the
Donsker--Varadhan representation to estimate the KL divergence $\DKL(p\,\|\,q)$ between the density $p$ of a state in
internal coordinates and a tractable base density $q$. Together with the cross-entropy between $p$ and $q$, this KL divergence gives the configurational entropy of the state
from its equilibrium frames alone (Fig.~\ref{fig:scheme}). The mean potential energy is an average over the same frames, and the
differences in mean energy and entropy between two states give $\Delta F$. The method needs no transitions between the states, collective variables or connecting paths. We test the method
on four systems, from an ideal chain with an exact entropy to alanine dipeptide in vacuum.

Let $p(x)$ be the density of a state in internal coordinates $x$ and $h[p] = -\int p(x)\ln p(x)\,dx$ its differential
entropy. For a normalized base density $q$ that can be sampled and evaluated and is positive wherever $p$ is nonzero,
\begin{equation}
  h[p] = -\mathbb{E}_p[\ln q] - \DKL(p\,\|\,q) .
  \label{eq:S}
\end{equation}
The cross-entropy $-\mathbb{E}_p[\ln q]$ is an average over the simulation frames. The KL divergence follows from the
Donsker--Varadhan representation, in which the supremum runs over functions $f(x)$,
\begin{equation}
  \DKL(p\,\|\,q) = \sup_f \left\{ \mathbb{E}_p[f] - \ln \mathbb{E}_q\!\left[e^{f}\right] \right\} .
  \label{eq:DV}
\end{equation}
The supremum is reached at $f = \ln(p/q)$ up to an additive constant. For this $f$, $q\,e^{f}/\mathbb{E}_q[e^{f}] = p$,
and $f$ is therefore the correction that turns $q$ into $p$. We represent $f$ by a feed-forward neural network and
maximize the right-hand side of Eq.~(\ref{eq:DV}), the objective, over the network parameters. With exact expectations,
any $f$ gives a lower bound on $\DKL(p\,\|\,q)$ and hence an upper bound on the
entropy. Since the entropy of each state is
overestimated, the error in an entropy difference can have either sign.

Internal coordinates remove the overall translation and rotation, and the entropy in units of $k_B$ is
\begin{equation}
  \frac{S}{k_B} = h[p] + \langle \ln J\rangle_p + C ,
  \label{eq:Sconf}
\end{equation}
where the Jacobian $J$ of the change from Cartesian to internal coordinates depends only on the bond lengths and bond
angles (Sec.~\ref{app:jacobian}~\cite{SM})\nocite{Go1976,Zhang2019,Thompson2022,Kingma2015}. The constant $C$
accounts for the removed translations and rotations and for the resolution of the numerical integration, and it is the same for the compared states.

We fit a separate base density to each state. To cover several sub-basins, we cluster the frames by $k$-means and fit a
mixture (Fig.~\ref{fig:scheme}d),
\begin{equation}
  \begin{split}
    q(x) & = \sum_{k=1}^{K} w_k\, \mathrm{LN}(b;\mu_k,\Sigma_k) \\
    & \quad \times \left[ (1-\epsilon)\, \mathrm{WN}(\tau;\nu_k,\Lambda_k) + \epsilon\,(2\pi)^{-n_\tau} \right] ,
  \end{split}
  \label{eq:q}
\end{equation}
where the weight $w_k$ is the fraction of the frames in cluster $k$. The positive coordinates $b$, such as bond lengths
and bond angles, are described by a multivariate log-normal density $\mathrm{LN}(b;\mu_k,\Sigma_k)$ (Fig.~\ref{fig:scheme}b), in which $\mu_k$ and $\Sigma_k$ are the mean and covariance of $\ln b$, respectively. The $n_\tau$ periodic coordinates $\tau$, such as torsions and turn angles, are
described by a multivariate wrapped normal density (Fig.~\ref{fig:scheme}c),
\[
  \mathrm{WN}(\tau;\nu,\Lambda) = \sum_{m\in\mathbb{Z}^{n_\tau}} \mathcal{N}(\tau + 2\pi m;\nu,\Lambda) ,
\]
with mean $\nu_k$ and covariance $\Lambda_k$ for component $k$. The
uniform term, with weight $\epsilon = 0.05$, covers regions that the wrapped normal density describes poorly. The number
of components is chosen by the cross-entropy on held-out training frames.

\begin{figure*}[!tb]
\centering
\includegraphics[width=\textwidth]{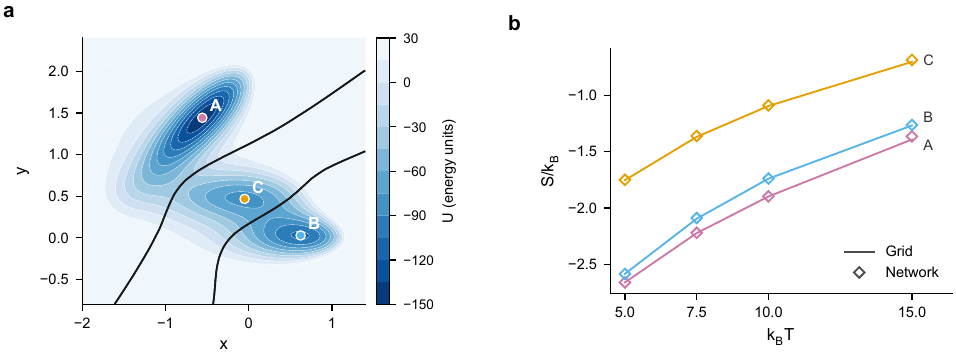}
\caption{M\"uller--Brown potential. (a) The potential with its three minima, in the units of the potential; black
lines separate the basins A, B and C. (b) Entropy $S/k_B$ of each basin against $k_BT$: lines, grid reference; open
diamonds, network estimate.}
\label{fig:mb}
\end{figure*}

\begin{figure*}[!tb]
\centering
\includegraphics[width=\textwidth]{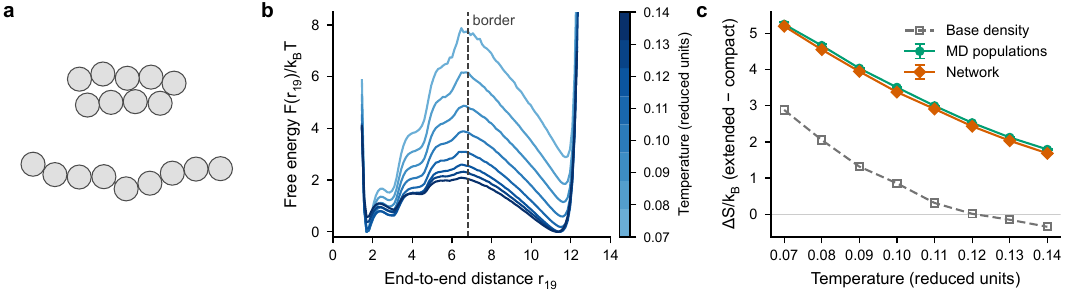}
\caption{Nine-bead peptide, in reduced units. (a) A conformation of the compact (top) and the extended (bottom) state
at $T = 0.08$, at the same scale. (b) Free energy along the end-to-end distance $r_{19}$ at every temperature, each
profile shifted so that its minimum is zero; the dashed line at $r_{19} = 6.8$ divides the two states. (c)
$\Delta S/k_B$, extended minus compact, against temperature: MD populations, with the bootstrap standard error over runs, and the
network, with the standard deviation over independent sets of simulations; gray dashed line, the estimate without the
network correction, that is, with $f = 0$ everywhere.}
\label{fig:nine}
\end{figure*}

Each training update estimates the two expectations in Eq.~(\ref{eq:DV}) from a mini-batch of frames and a fresh set of samples from $q$. The inputs comprise the
internal coordinates specified above and may include additional descriptors that provide direct access to collective
geometric features, such as non-bonded interatomic distances. Since these descriptors are computed from the internal
coordinates, $f$ remains a function of $x$, and $q$ remains a density over the internal coordinates alone. The last 20\% of the frames of each
state (for MD data, its last runs) are held out for validation. We keep the checkpoint with the highest smoothed
objective on the validation frames and evaluate $\DKL(p\,\|\,q)$ on these frames with a new set of samples from $q$ (Sec.~\ref{app:details}~\cite{SM}).

\textit{Exact references.} For a planar ideal chain of $n$ beads with rigid bonds, the $n-2$ turn angles are
independent and uniformly distributed, and $S/k_B = (n-2)\ln 2\pi$. All coordinates are periodic, and $q$ has only the
periodic factor of Eq.~(\ref{eq:q}), with a single component. Its maximum is about twice its minimum, and the
cross-entropy term in Eq.~(\ref{eq:S}) alone exceeds the exact entropy by 1.7 to 2.0\%. For chains of 3 to 33 beads, the network removes more than 99\% of this
error, and the estimate deviates from the exact value by at most $0.0081\,k_B$ (Fig.~\ref{fig:chain}~\cite{SM}). The
residual error is positive at every chain length, in agreement with the upper bound.

The M\"uller--Brown potential~\cite{Muller1979} has three basins, A, B and C (Fig.~\ref{fig:mb}a). At $k_BT = 5$, 7.5, 10 and 15, in the energy units of the potential, we sample each basin from its Boltzmann density on a fine grid, which gives the exact entropy by numerical integration. The coordinates $x$ and $y$, shifted to positive values, are
described by the log-normal factor of Eq.~(\ref{eq:q}) alone. The basin entropies and their differences agree with the exact values
at every temperature (Fig.~\ref{fig:mb}b), and the errors in the population ratios are at most 2.3\%. Two of the twelve
basin estimates lie below the exact value, by at most $0.001\,k_B$, because the bound holds only for exact expectations and can be violated with finite
samples.

\begin{figure*}[!tb]
\centering
\includegraphics[width=\textwidth]{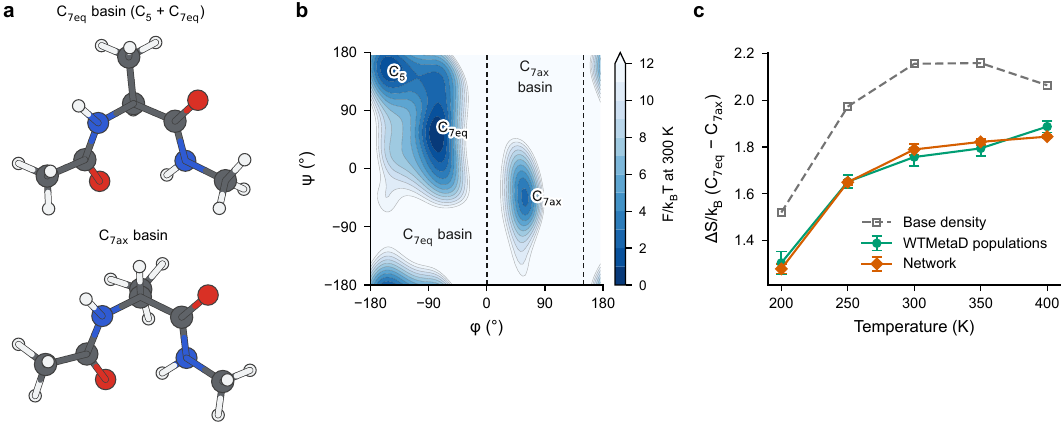}
\caption{Alanine dipeptide in vacuum. (a) A low-energy structure of each basin. (b) Free energy
$F(\varphi,\psi)$ at 300\,K from well-tempered metadynamics (WTMetaD), with values above $12\,k_BT$ in the lightest color; dashed lines are the basin borders
at $\varphi = 0$ and $150^\circ$. (c) $\Delta S/k_B$ (\Ceq{} basin minus \Cax{} basin) against temperature: WTMetaD populations
(mean and standard error over 20 runs) and the network (mean and standard deviation over five fits that differ in their
random seed); gray dashed line, the estimate without the network correction, that is, with $f = 0$ everywhere.}
\label{fig:aldp}
\end{figure*}

\textit{Nine-bead peptide.} The third system is a planar coarse-grained peptide of nine beads with Lennard--Jones
interactions between all pairs and a positive charge on each end bead. It has a compact and an extended state
(Fig.~\ref{fig:nine}a) whose populations change with temperature. At each of eight temperatures from $T=0.07$ to 0.14,
in reduced units with $k_B=1$, ten unbiased MD runs, each of $1.8\times10^{9}$ steps, sample both states, with frequent transitions between them. We divide the states at
$r_{19}=6.8$, the maximum of the free energy along the end-to-end distance $r_{19}$ (Fig.~\ref{fig:nine}b). The
populations and mean energies of the two states in these runs give a direct $\Delta S$, and the network is trained on
the frames of each state from the same runs, with the distances between all 28 pairs of non-bonded beads as additional
inputs. The estimate $\Delta\hat S$ follows the direct $\Delta S$ over the whole temperature range, in which $\Delta S$ decreases from 5.25 to $1.79\,k_B$ (Fig.~\ref{fig:nine}c). It is lower by 0.05 to $0.13\,k_B$, which changes the population ratio by 5 to 12\%. From $T=0.08$ to 0.14, this offset exceeds the
standard error of the direct estimate and the variability across independent sets of simulations (at most
$0.03\,k_B$), and it is therefore systematic.

\textit{Alanine dipeptide.} Alanine dipeptide in vacuum is an all-atom model of a peptide backbone. We split its
conformational space into two basins separated by a high barrier~\cite{Naleem2023} (Fig.~\ref{fig:aldp}a,b). The \Ceq{}
basin, $\varphi < 0$ or $\varphi > 150^\circ$, joins the \Cfive{} and \Ceq{} conformers, and the \Cax{} basin is
$0 < \varphi < 150^\circ$. At 300\,K, unbiased MD enters \Cax{} only a few times per microsecond. We therefore simulate each basin separately with OpenMM~\cite{Eastman2024} and the Amber ff14SB force field~\cite{Maier2015}, with
20 runs of 50\,ns per basin at each of five temperatures from 200 to 400\,K. A restraint on $\varphi$ that is zero inside
the basin and grows quadratically beyond its border keeps each run in its basin. Only frames inside the basin are kept,
and they follow its Boltzmann density (Sec.~\ref{sec:md}~\cite{SM}). The reference is well-tempered metadynamics
(WTMetaD)~\cite{Barducci2008} biasing $\varphi$ and $\psi$, with $\Delta F$, $\Delta U$ and $\Delta S$ obtained by
reweighting with the final bias. The base density covers 60 internal coordinates (21 bond lengths, 20 bond angles and
19 torsions; Sec.~\ref{app:coords}~\cite{SM}). The network also receives all 210 non-bonded interatomic distances, and with these redundant inputs the
objective on the validation frames still rises to a plateau at every temperature (Fig.~\ref{fig:training}~\cite{SM}).

The estimates $\Delta\hat S$ follow the reference over the whole temperature range and capture the steep decrease of $\Delta S$
from 250 to 200\,K (Fig.~\ref{fig:aldp}c). Each estimate is the mean over five fits with
different random seeds, and their standard deviation, 0.007 to $0.023\,k_B$, is below the standard error of the
reference. At every temperature, $\Delta\hat S$ agrees with the reference within the 95\% confidence interval of their
difference, with deviations of at most $0.043\,k_B$ (2.3\%, at 400\,K) and $0.03\,k_B$ (1.5\%) on average. Combined
with the mean energy difference, the estimate gives $\Delta F$ within $0.06\,k_BT$ of the reference at all temperatures
and $0.03\,k_BT$ on average. The largest deviation of $\Delta F$, at 200\,K, changes the population ratio by about 6\%. The Jacobian term
$\langle\ln J\rangle$ in Eq.~(\ref{eq:Sconf}) contributes $0.06\,k_B$ to the entropy difference, more than the largest
deviation of $\Delta\hat S$. At 300\,K, $\Delta\hat S$ lies within $0.2\,k_B$ of the reference whenever the network is trained on 6\,ns or more of molecular dynamics data per basin, and increasing the training data from 8 to 32 runs of 49\,ns per basin
changes it by $0.027\,k_B$, less than the standard error of the reference (Fig.~\ref{fig:data}~\cite{SM}).

For all four systems, the estimated entropy and free energy differences agree closely with the exact or reference
values over the whole temperature range. The variational formulation leaves the choice of coordinates, base density and
network architecture open. The absence of invertibility and dimensionality-preservation constraints allows for flexible input representations, including overcomplete sets of descriptors, as exemplified by the pairwise distances used to augment the internal coordinates of the nine-bead peptide and the dipeptide.

The remaining deviations are largest in states with strongly coupled coordinates. Compared with the extended state, the compact state of the nine-bead peptide needs many more base-density components, and the KL divergence that the network estimates from this base density is more than an order of magnitude larger (Table~\ref{tab:nineKL}~\cite{SM}). The part of
$\DKL(p\,\|\,q)$ that the network misses raises the estimated entropy of the compact state, and $\Delta\hat S$ is therefore too
low over the whole temperature range. In this state, $q$ overlaps poorly with $p$, and the second term of
Eq.~(\ref{eq:DV}), estimated from a finite number of samples from $q$, is dominated by the few samples with large $e^{f}$ (Sec.~\ref{app:details}~\cite{SM}). Networks of different widths yield
nearly identical values of $\Delta\hat S$
(Table~\ref{tab:width}~\cite{SM}), suggesting that, for such states,
improving the ability of the base density to capture correlations between
coordinates is likely to be more effective in reducing the error than
increasing the network width.

The present results demonstrate that fluctuations within metastable
states contain sufficient information to estimate their relative
thermodynamic stability. Beyond comparing the stability of given states, the ability to quantify it without sampling transitions between them may prove useful in the design
and engineering of free energy landscapes~\cite{Mendels2022FEST,
Mendels2023FEST,Zhilkin2026,Medaparambath2026,Zick2026}.
 Future work will focus on extending the approach to larger molecular systems.

\begin{acknowledgments}
This work was supported by the Israel Science Foundation (Grant No. 1181/24) and by the Center for Integration in
Science, Israel Ministry of Aliyah and Integration. Research at Perimeter Institute is supported in part by the
Government of Canada through the Department of Innovation, Science and Economic Development and by the Province of
Ontario through the Ministry of Colleges, Universities, Research Excellence and Security.
\end{acknowledgments}

\textit{Data availability.} The code and data that support the findings of this study will be made publicly available
upon publication. The data will be deposited in the Zenodo repository.

\textit{Conflicts of interest.} The authors declare no conflict of interest.

\textit{AI disclosure.} During the preparation of this work, the authors used Claude Opus 5.5 (Anthropic) and ChatGPT 6 (OpenAI) to assist with
writing the manuscript, format the LaTeX template, generate parts of the code, and search for and verify references.
The authors reviewed and critically assessed the AI-assisted outputs and take full responsibility for the content of
the publication.

\bibliography{refs_arxiv}

\clearpage
\onecolumngrid
\setcounter{secnumdepth}{3}
\setcounter{section}{0}\renewcommand{\thesection}{S\arabic{section}}\renewcommand{\theHsection}{S\arabic{section}}
\setcounter{figure}{0}\renewcommand{\thefigure}{S\arabic{figure}}\renewcommand{\theHfigure}{S\arabic{figure}}
\setcounter{table}{0}\renewcommand{\thetable}{S\arabic{table}}\renewcommand{\theHtable}{S\arabic{table}}
\setcounter{equation}{0}\renewcommand{\theequation}{S\arabic{equation}}\renewcommand{\theHequation}{S\arabic{equation}}
\begin{center}
{\large\bfseries Supplemental Material for ``Conformational Free Energies from Within-State Fluctuations''}\\[6pt]
Eli Eydlin, Zohar Ringel, and Dan Mendels
\end{center}

The Supplemental Material contains the computational details (Section~\ref{app:details}); the Jacobian of the internal
coordinates (Section~\ref{app:jacobian}); the internal coordinates of alanine dipeptide (Section~\ref{app:coords}); tables of
the entropies and entropy differences of the four systems, the base density and the network correction for the ideal
chain, and diagnostics of the base density and the network for the nine-bead peptide (Section~\ref{app:tables}); and the
dependence of the alanine dipeptide estimates on the amount of training data (Section~\ref{app:data}).

\section{Computational details}
\label{app:details}

\paragraph{Ideal chain.}We consider two-dimensional chains of 3, 5, 9, 17 and 33 beads with rigid bonds.
Each turn angle is drawn independently from a uniform distribution over $(-\pi,\pi]$,
with 800\,000 frames used for training and 200\,000 for validation. The base density $q$
consists of a single component. The network input comprises $\sin k\theta$ and $\cos k\theta$,
with $k=1$--3, for each turn angle $\theta$, together with the distances between all pairs of non-bonded beads.

\paragraph{M\"uller--Brown potential.} The domain is defined by $-2.0 \le x \le 1.4$ and $-0.8 \le y \le 2.4$. Each point is
assigned to basin A, B, or C by steepest descent to one of the three minima at
$(-0.558, 1.442)$, $(0.623, 0.028)$, and $(-0.050, 0.467)$, using a $400\times400$ grid
of basin labels. The reference entropy $h[p]$ of each basin, expressed in the coordinate
units of the potential, is computed by numerical quadrature on a $3000\times3000$ grid
over the domain. At each of the four temperatures, $k_BT = 5$, 7.5, 10, and 15, one
million samples per basin are drawn by Monte Carlo from the same grid density. For each
sample, a grid cell is selected with probability proportional to $e^{-U/k_BT}$, and a
point is drawn uniformly within the cell. The reference thus corresponds to the exact
entropy of the sampled density. Refining the grid from $750\times750$ to $4500\times4500$
changes the reference entropy by less than $4\times10^{-4}\,k_B$. The last 20\% of the samples
are reserved for validation.

Since neither coordinate is periodic, the base density $q$ is constructed as a mixture
of two-dimensional log-normal densities. To satisfy the positivity requirement of the
log-normal distribution, both the base density and the network use the shifted
coordinates $x+2.5$ and $y+1.5$, which are positive throughout the domain.
The base density consists of a single component for nine of the twelve basin--temperature
combinations and two components for the remaining three (basin B at $k_BT=10$ and 15,
and basin C at $k_BT=15$). The network input is a two-dimensional vector containing the
whitened logarithms of the shifted coordinates.

\paragraph{Nine-bead peptide.} The peptide is simulated using LAMMPS~\cite{Thompson2022} (version 22 Jul 2025, update 3)
in two dimensions, in reduced units, and within a periodic box of size $200\times200$.
Lennard--Jones interactions with $\epsilon=0.3$ and $\sigma=1.5$ act between all pairs
of beads, including bonded pairs. The two terminal beads each carry a charge of $+0.8$
and interact through an unscreened Coulomb potential. Over the temperature range
$T=0.07$ to 0.14, $k_BT$ corresponds to approximately one-quarter to one-half of $\epsilon$.
Both bond lengths and bond angles are governed by harmonic potentials, with a bond
spring constant of 80.15 and an equilibrium length of 1.5, and an angular force constant
of 0.25 and an equilibrium angle of $180^\circ$. The dynamics are simulated using a
Langevin thermostat with a damping parameter of 1.0 and a time step of 0.005.
At each temperature, ten independent simulations with different random seeds are
initiated from a straight-chain configuration. Each simulation consists of
$1.8\times10^{9}$ integration steps, yielding 450\,000 saved frames. The two states
are separated at an end-to-end distance of $r_{19}=6.8$, corresponding to the maximum
of the free-energy barrier along this coordinate, whose height is several $k_BT$, depending on the temperature.

\paragraph{Alanine dipeptide.} The dipeptide (22 atoms, including acetyl and N-methylamide caps) is simulated in vacuum
using OpenMM~\cite{Eastman2024} (version 8.3.1) and the Amber ff14SB force
field~\cite{Maier2015}. No interaction cutoffs or constraints are applied, so that
the simulations sample the unconstrained canonical distribution. The equations of motion
are integrated using the Langevin middle integrator~\cite{Zhang2019}, with a time step of
1\,fs and a friction coefficient of 1\,ps$^{-1}$. Positions and energies are recorded
every 1\,ps.

\label{sec:md}The method requires equilibrium samples from each state. Frames
from runs that cross between the states can be used once each frame is assigned to its state. A rarely visited state, however, holds the system for only a small fraction of the time, so plain runs collect too
few of its frames. Such a state can be simulated
with a restraint that keeps the run inside it. The restraint is zero inside the state and grows as $k d^2$ with the
distance $d$ past the border, so the frames inside the state follow its Boltzmann density; frames outside the state
are dropped. The number of frames of each state can then be chosen freely, because the populations follow from the free energies of the states, which do not depend on the number of frames.

Each basin is simulated at five temperatures (200, 250, 300, 350, and 400\,K),
with 20 independent runs of 50\,ns at each temperature. The runs differ only in their
random seed and are initialized from the same structure, obtained by restrained energy
minimization at the characteristic backbone angles of the respective basin
($\varphi,\psi = 70^\circ,-60^\circ$ for \Cax{} and $-80^\circ,70^\circ$ for \Ceq{}).
The restraint constant is $k=1000$\,kJ\,mol$^{-1}$\,rad$^{-2}$, and $d$ denotes the
angular distance beyond the basin boundary. The \Cax{} basin is defined by
$0^\circ < \varphi < 150^\circ$, and the \Ceq{} basin by its complement.
Each run begins with 100\,ps of equilibration under the restraint. The first 1\,ns
of the production trajectory is discarded, leaving 49\,ns per run, from which only
frames within the respective basin are retained. Of the 20 runs per basin, runs 1--16 are used for training and runs 17--20 for validation. For the analysis of convergence with respect
to the amount of training data at 300\,K (Section~\ref{app:data}), runs 1--16
of each basin are used for training, supplemented by 16 additional runs (21--36), performed at 300\,K only, for the 32-run fit.

Well-tempered metadynamics simulations are performed using the OpenMM implementation,
with $\varphi$ and $\psi$ as the biased collective variables. At each temperature,
20 independent runs of 100\,ns are performed, depositing Gaussians of initial height
1.2\,kJ\,mol$^{-1}$ and width 0.35\,rad every 500 integration steps, with a bias factor
of 6. The first 50\,ns of each trajectory are discarded, and the remaining frames
are reweighted using $w=\exp[V(\varphi,\psi)/k_BT]$, where $V$ is the final bias
potential of the corresponding run. The error bars represent standard errors
computed across the 20 independent runs.

\paragraph{Base density.} For all systems except the ideal chain, for which $q$ consists
of a single component, clustering is performed in a whitened
feature space constructed from a single-component fit.
For molecular systems, this representation comprises the
whitened logarithms of bond lengths and bond angles, together
with the sines and cosines of the torsion or turn angles.
For the M\"uller--Brown potential, it comprises the whitened
logarithms of the shifted coordinates $x$ and $y$.

For each cluster, the parameters of the log-normal density
are obtained from the means and covariances of the logarithms
of the corresponding coordinates. For periodic coordinates,
the means are given by the circular means, and the covariances are computed from the wrapped deviations about these means.
The wrapped normal density is evaluated by summing over the periodic images of the angles with a standard deviation above 0.5\,rad, and the images left out carry a relative weight below $10^{-5}$. Samples of $q$ are drawn exactly. If a component has more than seven such angles, their correlations are dropped, so that $q$ is simpler but remains a valid density.

To determine the number of components, we fit candidate mixtures to a subset of the training frames and evaluate their cross-entropy on the remaining training frames. Since a lower cross-entropy corresponds to a smaller divergence, we select the smallest number of components for which increasing to the next candidate reduces the cross-entropy by less than $0.02\,k_B$. The candidate numbers of components are
$K\in\{1,2,4,8,12,16,24\}$. If none of the successive
increases satisfies this criterion, we use $K=24$.

\paragraph{Network and training.}
The network consists of three hidden layers of 256 units
with SiLU activation and an output activation of
$12\tanh(\cdot)$. It is trained using Adam~\cite{Kingma2015},
with a learning rate of $10^{-3}$ and a weight decay of
$10^{-5}$. Each training update uses a mini-batch of 512
frames and 819\,200 samples from $q$ for the nine-bead
peptide or 204\,800 for the other systems.

\begin{figure}[H]
\centering
\includegraphics[width=0.68\textwidth]{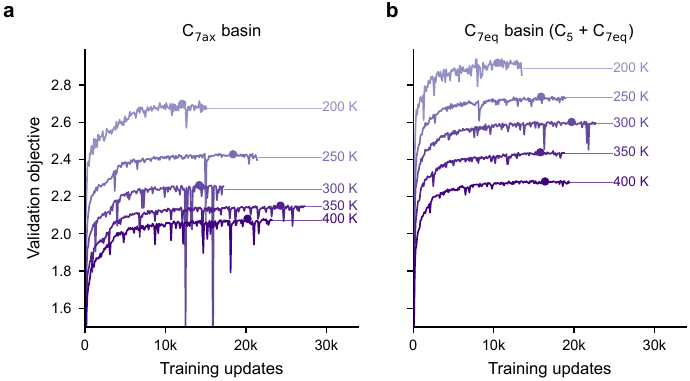}
\caption{Alanine dipeptide: objective of Eq.~(\ref{eq:DV}) on the validation frames during training, for each basin,
one line per temperature, labeled at its end; the dot marks the selected checkpoint, the one with the highest smoothed value. Training stops after 3000 updates without improvement, so the curves end at different updates; isolated drops below the axis range are clipped.}
\label{fig:training}
\end{figure}

The validation objective is evaluated every 100 updates
using a fixed set of samples from $q$, containing 16 times
as many samples as used in a single training update.
The objective is smoothed over five consecutive evaluations.
The final evaluation uses a newly drawn set of the same
size, with $N$ in Eq.~(\ref{eq:ess}) denoting the number
of samples in this set. Training is terminated after
3000 updates without improvement, with a minimum of
3000 updates and a maximum of 20\,000 for the nine-bead
peptide and 30\,000 for the other systems. For alanine
dipeptide, the validation objective increases and reaches
a plateau at every temperature (Fig.~\ref{fig:training}).

For each state, up to $10^{6}$ frames are selected at
evenly spaced intervals from the pooled trajectories.
The logarithms of the bond lengths and bond angles are
whitened using the mean and covariance computed over the
training frames. Each torsion or turn angle $\tau$ is
represented by $\sin k\tau$ and $\cos k\tau$, with $k=1$--3.
For the chains and the dipeptide, the non-bonded interatomic distances are included as additional inputs.

The network estimates reported in the tables and figures
are obtained from a single fit per state and temperature,
except for alanine dipeptide, for which the estimates are
averaged over five fits differing only in their random seed.
The seed controls the clustering used to construct $q$,
the initialization of the network parameters, the order
of the mini-batches, and the sampling from $q$.

The error bars associated with the network estimates in
Figs.~\ref{fig:nine}c and \ref{fig:aldp}c represent standard
deviations across repeated fits. For the nine-bead peptide,
these include fits to three additional independent sets
of ten simulation trajectories per temperature, generated
using different simulation seeds. For alanine dipeptide,
the simulation frames and their partition into training
and validation sets remain fixed, and only the training
seed varies.

\paragraph{Effective sample fraction.} A few samples from $q$ with a large value of $f$ can dominate the average over
$q$ in Eq.~(\ref{eq:DV}) and raise the estimated entropy. The effective sample fraction of the samples from $q$ in the final evaluation,
\begin{equation}
  \eta = \frac{\left(\sum_{i=1}^{N} e^{f(x_i)}\right)^2}{N\sum_{i=1}^{N} e^{2f(x_i)}} , \qquad x_i \sim q ,
  \label{eq:ess}
\end{equation}
flags such a fit. It is an importance-weight diagnostic, unrelated to the autocorrelation of the MD frames. Every fit used in the figures and tables has $\eta N > 5000$, and a fit
below this value is repeated with the next training seed.

\paragraph{Held-out frames.} With exact expectations, any network $f$ gives a lower bound on $D_{\mathrm{KL}}(p\,\|\,q)$
[Eq.~(\ref{eq:DV}) of the main text], so choosing the checkpoint on the validation frames can raise the estimate only by
the statistical error of the validation averages. Scoring on new samples and simulation runs that took part in neither
training nor checkpoint selection changes $\Delta F$ by at most $0.05\,k_BT$ in all systems and at all temperatures.

\section{Jacobian of the internal coordinates}
\label{app:jacobian}

\begin{figure}[H]
\centering
\includegraphics[width=0.60\textwidth]{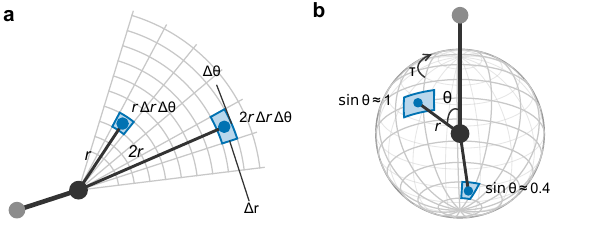}
\caption{Cartesian volume of a cell of internal coordinates. (a) In the plane, cells with the same steps $\Delta r$
and $\Delta\theta$ about a bead have the area $r\,\Delta r\,\Delta\theta$, which doubles when the bond is twice as
long. (b) In three dimensions, cells with the same steps $\Delta\theta$ and $\Delta\tau$ on the sphere of radius $r$
about an atom, with the polar axis pointing to the previous atom (gray), have the volume
$r^2\sin\theta\,\Delta r\,\Delta\theta\,\Delta\tau$, which shrinks near the axis.}
\label{fig:jacobian}
\end{figure}

The configurational entropy $S$ is defined in terms of the Cartesian coordinates
$\mathbf{X}$ of the atoms, whereas the differential entropy $h[p]$ is evaluated
in internal coordinates $x$. Separating the translational and rotational degrees of
freedom, the Cartesian volume element can be written as
\begin{equation}
  d\mathbf{X} = J(x)\,dx\,d\mathbf{R}\,d\Omega,
\end{equation}
where $\mathbf{R}$ and $\Omega$ denote the translational and rotational coordinates,
$d\Omega$ is the rotational volume element, and $J(x)$ is the configuration-dependent
Jacobian factor associated with the internal coordinates. If $J$ were constant, it would shift the entropy of every state
by the same amount, which would cancel in $\Delta S$. For internal coordinates,
however, $J$ generally varies with the molecular configuration
(Fig.~\ref{fig:jacobian}).

Assuming that the overall translation and rotation are uniformly distributed
and independent of the internal coordinates, the probability density in
Cartesian coordinates is
\begin{equation}
  P(\mathbf{X}) = \frac{p(x)}{J(x)\,V_0},
\end{equation}
where $V_0$ is the combined volume of the translational and rotational degrees
of freedom ($8\pi^2 V$ in three dimensions, with $V$ the translational volume, and $2\pi A$ in the plane, with $A$ the area).
Integrating over these degrees of freedom gives
\begin{equation}
  \begin{aligned}
    \frac{S}{k_B}
    &= -\int P(\mathbf{X})\ln P(\mathbf{X})\,d\mathbf{X} \\
    &= -\int p(x)\ln\frac{p(x)}{J(x)\,V_0}\,dx \\
    &= h[p] + \langle\ln J\rangle_p + \ln V_0 ,
  \end{aligned}
\end{equation}
which recovers Eq.~(\ref{eq:Sconf}) with $C=\ln V_0$. This constant cancels
in entropy differences between states with the same translational and
rotational volumes.

For the M\"uller--Brown potential, $x$ and $y$ are already Cartesian
coordinates, so $J=1$. For the planar chains (the ideal chain and the
nine-bead peptide), the position of bead $k+1$ is given by
\begin{equation}
  \mathbf{x}_{k+1} =
  \mathbf{x}_k + r_k(\cos\alpha_k,\sin\alpha_k),
\end{equation}
where $\alpha_k=\alpha_{k-1}+\theta_k$ is the orientation of bond $k$,
obtained by adding the turn angle $\theta_k$ to the orientation of the
preceding bond. With the positions of the preceding beads fixed, $r_k$
and $\theta_k$ serve as polar coordinates of bead $k+1$ relative to
bead $k$. The corresponding area element is
\begin{equation}
  d^2\mathbf{x}_{k+1} = r_k\,dr_k\,d\theta_k
\end{equation}
(Fig.~\ref{fig:jacobian}a). Since the beads are positioned sequentially
relative to the preceding beads, the Jacobian is the product of the
individual factors. The position of the first bead specifies the overall
translation, and the orientation of the first bond specifies the overall
rotation. After separating these degrees of freedom, the internal-coordinate
Jacobian is
\begin{equation}
  J(x) = \prod_i r_i,
\end{equation}
where the product runs over all bonds. For the ideal chain, the bond lengths
are fixed, so this factor is constant and does not affect entropy differences
computed using the turn-angle distribution.

For alanine dipeptide, in three dimensions, the position of each additional
atom is specified by a bond length $r$, a bond angle $\theta$, and a torsion
angle $\tau$ (Table~\ref{tab:zmatrix}). These serve as spherical coordinates centered on the atom
to which the new atom is bonded, with the polar axis pointing toward the
preceding reference atom. The corresponding volume element is
\begin{equation}
  d^3\mathbf{x} = r^2\sin\theta\,dr\,d\theta\,d\tau
\end{equation}
(Fig.~\ref{fig:jacobian}b). The second atom requires only a bond length,
and the third requires a bond length and a bond angle; the remaining
angular coordinates specify the overall rotation of the molecule.
After separating the translational and rotational degrees of freedom,
the internal-coordinate Jacobian is
\begin{equation}
  J(x) = \prod_i r_i^2 \prod_j \sin\theta_j,
\end{equation}
where the products run over all bond lengths and bond angles, respectively.
The torsion angles introduce no additional Jacobian factor~\cite{Go1976}.

\section{Internal coordinates}
\label{app:coords}

The internal coordinates are bond lengths, bond angles and torsions for the dipeptide, and bond lengths and turn angles for the planar chains. In the dipeptide, each atom is placed by its
distance to a bonded atom, the bond angle with a second atom and the torsion with a third, all placed before it
(Table~\ref{tab:zmatrix}). Where several atoms are bonded to the same atom, as the hydrogens of a methyl group are,
the torsion of one of them is measured along the chain and the torsions of the others from another atom bonded to that atom (marked * in Table~\ref{tab:zmatrix}). These torsions therefore stay narrow when the group rotates. The $3n-6$ coordinates of the $n$ atoms ($2n-3$ in the plane) determine the configuration with no
constraints between them.

\begin{table}[H]
\centering\small
\renewcommand{\arraystretch}{1.1}
\caption{Alanine dipeptide: internal coordinates. Each atom is placed by its bond length to the atom in the second
column, its bond angle with the atom in the third and its torsion with the atom in the fourth. The torsions marked *
are measured from an atom bonded to the same atom as the placed one. C$_\mathrm{M}$ and H$_\mathrm{M}$ are the methyl
carbon and hydrogens of the caps.}
\label{tab:zmatrix}
\begin{tabular}{@{}llll@{}}
\toprule
Atom & Bond & Angle & Torsion \\
\midrule
ACE C & & & \\
ALA N & ACE C & & \\
ALA C$_\alpha$ & ALA N & ACE C & \\
ALA C & ALA C$_\alpha$ & ALA N & ACE C ($\varphi$) \\
NME N & ALA C & ALA C$_\alpha$ & ALA N ($\psi$) \\
NME C$_\mathrm{M}$ & NME N & ALA C & ALA C$_\alpha$ ($\omega$) \\
ACE O & ACE C & ALA N & ALA C$_\alpha$ \\
ACE C$_\mathrm{M}$ & ACE C & ALA N & ACE O* \\
ACE H$_\mathrm{M}$1 & ACE C$_\mathrm{M}$ & ACE C & ALA N \\
ACE H$_\mathrm{M}$2 & ACE C$_\mathrm{M}$ & ACE C & ACE H$_\mathrm{M}$1* \\
ACE H$_\mathrm{M}$3 & ACE C$_\mathrm{M}$ & ACE C & ACE H$_\mathrm{M}$1* \\
ALA H & ALA N & ALA C$_\alpha$ & ACE C* \\
ALA H$_\alpha$ & ALA C$_\alpha$ & ALA N & ALA C* \\
ALA C$_\beta$ & ALA C$_\alpha$ & ALA N & ALA C* \\
ALA H$_\beta$1 & ALA C$_\beta$ & ALA C$_\alpha$ & ALA N \\
ALA H$_\beta$2 & ALA C$_\beta$ & ALA C$_\alpha$ & ALA H$_\beta$1* \\
ALA H$_\beta$3 & ALA C$_\beta$ & ALA C$_\alpha$ & ALA H$_\beta$1* \\
ALA O & ALA C & ALA C$_\alpha$ & NME N* \\
NME H & NME N & ALA C & NME C$_\mathrm{M}$* \\
NME H$_\mathrm{M}$1 & NME C$_\mathrm{M}$ & NME N & ALA C \\
NME H$_\mathrm{M}$2 & NME C$_\mathrm{M}$ & NME N & NME H$_\mathrm{M}$1* \\
NME H$_\mathrm{M}$3 & NME C$_\mathrm{M}$ & NME N & NME H$_\mathrm{M}$1* \\
\bottomrule
\end{tabular}
\end{table}

\section{Additional results}
\label{app:tables}

\subsection*{Ideal chain}

\begin{figure}[!tb]
\centering
\includegraphics[width=\textwidth]{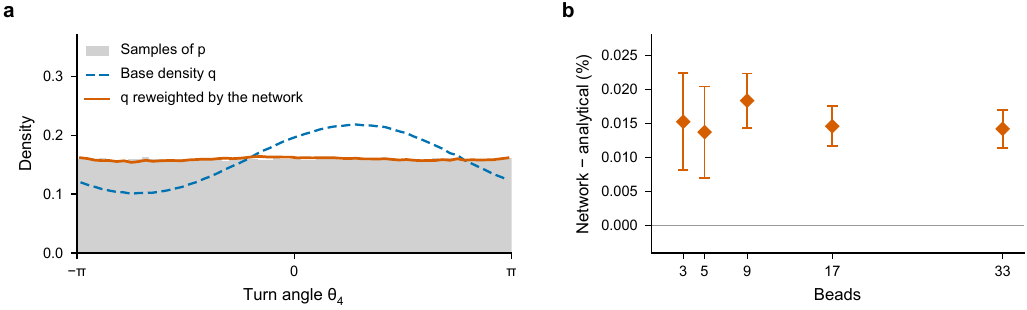}
\caption{Ideal chain. (a) Distribution of one turn angle in a nine-bead ideal chain: histogram obtained by direct sampling, the base density $q$ (a wrapped normal distribution with a 5\% uniform component), and $q$ reweighted by the trained network, $q\,e^{f}/\mathbb{E}_q[e^{f}]$. The latter two are shown as histograms constructed from the same $4\times10^{6}$ samples of $q$. (b) Difference between the network and the analytical entropy for each chain length, as a percentage of the analytical entropy; bars show the standard deviation over three fits that differ in their samples and their training seed.}
\label{fig:chain}
\end{figure}

Table~\ref{tab:chain} gives the entropies of the ideal chain, whose deviations are plotted in Fig.~\ref{fig:chain}b.
When fitted to the uniform samples, the base density is approximately twice as high at its maximum as at its minimum, and the network corrects this discrepancy (Fig.~\ref{fig:chain}a).

\begin{table}[H]
\centering\small
\renewcommand{\arraystretch}{1.15}
\caption{Ideal chain: analytical and network entropy $S/k_B$ for the number of beads shown. The deviation is
computed from unrounded values.}
\label{tab:chain}
\begin{tabular}{@{}lccccc@{}}
\toprule
 & \multicolumn{5}{c}{Number of beads} \\
\cmidrule(l){2-6}
 & 3 & 5 & 9 & 17 & 33 \\
\midrule
Analytical & 1.8379 & 5.5136 & 12.8651 & 27.5682 & 56.9742 \\
Network & 1.8382 & 5.5144 & 12.8675 & 27.5722 & 56.9823 \\
\midrule
Network $-$ analytical & $2.8\times10^{-4}$ & $7.6\times10^{-4}$ & $2.4\times10^{-3}$ & $4.0\times10^{-3}$ & $8.1\times10^{-3}$ \\
\bottomrule
\end{tabular}
\end{table}

\subsection*{M\"uller--Brown potential}

Table~\ref{tab:mb} gives the entropies plotted in Fig.~\ref{fig:mb}b of the main text and the entropy differences between the basins.

\begin{table}[H]
\centering\small
\renewcommand{\arraystretch}{1.15}
\caption{M\"uller--Brown potential: grid-quadrature reference and network entropy $S/k_B$ of each basin at four
temperatures, and the entropy differences of basins B and C from basin A. The deviations are computed from unrounded
values. The change in a population ratio is $e^{\delta}-1$ for the deviation $\delta$ of the entropy difference, at fixed
$\Delta U$.}
\label{tab:mb}
\begin{tabular}{@{}lcccc@{}}
\toprule
 & \multicolumn{4}{c}{$k_BT$} \\
\cmidrule(l){2-5}
 & 5 & 7.5 & 10 & 15 \\
\midrule
\multicolumn{5}{@{}l}{\emph{Basin A}} \\
Grid & $-2.662$ & $-2.224$ & $-1.899$ & $-1.392$ \\
Network & $-2.662$ & $-2.221$ & $-1.898$ & $-1.365$ \\
Network $-$ grid & $-5.0\times10^{-4}$ & $+3.0\times10^{-3}$ & $+1.1\times10^{-3}$ & $+2.7\times10^{-2}$ \\
\midrule
\multicolumn{5}{@{}l}{\emph{Basin B}} \\
Grid & $-2.586$ & $-2.096$ & $-1.741$ & $-1.268$ \\
Network & $-2.587$ & $-2.090$ & $-1.740$ & $-1.264$ \\
Network $-$ grid & $-9.4\times10^{-4}$ & $+6.0\times10^{-3}$ & $+9.4\times10^{-4}$ & $+4.0\times10^{-3}$ \\
\midrule
\multicolumn{5}{@{}l}{\emph{Basin C}} \\
Grid & $-1.754$ & $-1.369$ & $-1.095$ & $-0.703$ \\
Network & $-1.751$ & $-1.361$ & $-1.089$ & $-0.686$ \\
Network $-$ grid & $+3.1\times10^{-3}$ & $+8.0\times10^{-3}$ & $+5.4\times10^{-3}$ & $+1.7\times10^{-2}$ \\
\midrule
\multicolumn{5}{@{}l}{\emph{Difference B $-$ A}} \\
Grid & $0.076$ & $0.128$ & $0.158$ & $0.124$ \\
Network & $0.076$ & $0.131$ & $0.158$ & $0.101$ \\
Network $-$ grid & $-4.4\times10^{-4}$ & $+3.0\times10^{-3}$ & $-1.7\times10^{-4}$ & $-2.3\times10^{-2}$ \\
Change in $P_B/P_A$ (\%) & $-0.04$ & $+0.30$ & $-0.02$ & $-2.3$ \\
\midrule
\multicolumn{5}{@{}l}{\emph{Difference C $-$ A}} \\
Grid & $0.908$ & $0.855$ & $0.804$ & $0.689$ \\
Network & $0.912$ & $0.860$ & $0.808$ & $0.679$ \\
Network $-$ grid & $+3.6\times10^{-3}$ & $+5.0\times10^{-3}$ & $+4.2\times10^{-3}$ & $-1.0\times10^{-2}$ \\
Change in $P_C/P_A$ (\%) & $+0.36$ & $+0.50$ & $+0.43$ & $-1.0$ \\
\bottomrule
\end{tabular}
\end{table}

\subsection*{Nine-bead peptide}

Table~\ref{tab:nineKL} gives the number of components of $q$ and the objective on the validation frames for each state of the nine-bead peptide, and Table~\ref{tab:width} gives the effect of the network width on the entropy difference.

\begin{table}[H]
\centering\small
\renewcommand{\arraystretch}{1.15}
\caption{Nine-bead peptide: number of components of $q$ and objective of Eq.~(\ref{eq:DV}) on the validation
frames at the selected checkpoint, an estimate of $D_{\mathrm{KL}}(p\|q)$, for each state.}
\label{tab:nineKL}
\begin{tabular}{@{}c cc @{\hskip 1.4em} cc@{}}
\toprule
 & \multicolumn{2}{c}{Components of $q$} & \multicolumn{2}{c}{Validation objective} \\
\cmidrule(lr){2-3}\cmidrule(l){4-5}
$T$ & compact & extended & compact & extended \\
\midrule
0.07 & 16 & 1 & 2.38 & 0.06 \\
0.08 & 16 & 1 & 2.57 & 0.07 \\
0.09 & 24 & 1 & 2.71 & 0.08 \\
0.10 & 24 & 1 & 2.61 & 0.09 \\
0.11 & 16 & 1 & 2.70 & 0.10 \\
0.12 & 16 & 1 & 2.53 & 0.11 \\
0.13 & 24 & 1 & 2.31 & 0.12 \\
0.14 & 24 & 1 & 2.16 & 0.13 \\
\bottomrule
\end{tabular}
\end{table}

\begin{table}[H]
\centering\small
\renewcommand{\arraystretch}{1.15}
\caption{Nine-bead peptide: effect of the network width. Entropy difference $\Delta\hat S/k_B$, extended minus
compact, and objective of Eq.~(\ref{eq:DV}) on the validation frames for each state, for networks with three hidden
layers of the width shown, trained on the same frames as the main results; the direct value is from the same frames.}
\label{tab:width}
\begin{tabular}{@{}c r c cc@{}}
\toprule
 & & & \multicolumn{2}{c}{Validation objective} \\
\cmidrule(l){4-5}
$T$ & Units per layer & $\Delta\hat S/k_B$ & compact & extended \\
\midrule
0.10 & 128 & 3.343 & 2.58 & 0.09 \\
 & 256 & 3.378 & 2.61 & 0.09 \\
 & 512 & 3.364 & 2.60 & 0.09 \\
 & 1024 & 3.349 & 2.58 & 0.09 \\
 & direct & 3.508 & & \\
\midrule
0.14 & 128 & 1.659 & 2.14 & 0.13 \\
 & 256 & 1.684 & 2.16 & 0.13 \\
 & 512 & 1.666 & 2.15 & 0.13 \\
 & 1024 & 1.673 & 2.15 & 0.13 \\
 & direct & 1.791 & & \\
\bottomrule
\end{tabular}
\end{table}

\subsection*{Alanine dipeptide}

Table~\ref{tab:aldp} gives the entropy and free energy differences of alanine dipeptide, with the entropy differences plotted in Fig.~\ref{fig:aldp}c of the main text.

\begin{table}[H]
\centering\small
\renewcommand{\arraystretch}{1.15}
\caption{Alanine dipeptide: \Ceq{} basin minus \Cax{} basin, from well-tempered metadynamics (WTMetaD; $\pm$ standard
error over 20 runs) and from the network (mean $\pm$ standard deviation over five fits per temperature that differ in their random seed; for $\Delta F$, this standard deviation is combined with the bootstrap standard error of $\Delta U$ over the basin-restrained runs).}
\label{tab:aldp}
\begin{tabular}{@{}rrrrrrr@{}}
\toprule
 & \multicolumn{3}{c}{$\Delta S/k_B$} & \multicolumn{3}{c}{$\Delta F/k_BT$} \\
\cmidrule(lr){2-4}\cmidrule(l){5-7}
$T$ (K) & WTMetaD & Network & Network $-$ ref. & WTMetaD & Network & Network $-$ ref. \\
\midrule
200 & $1.304\pm0.049$ & $1.279\pm0.020$ & $-0.025$ & $-4.461\pm0.027$ & $-4.401\pm0.022$ & $+0.059$ \\
250 & $1.652\pm0.029$ & $1.650\pm0.011$ & $-0.002$ & $-3.887\pm0.016$ & $-3.911\pm0.017$ & $-0.024$ \\
300 & $1.757\pm0.039$ & $1.790\pm0.023$ & $+0.032$ & $-3.524\pm0.010$ & $-3.511\pm0.025$ & $+0.013$ \\
350 & $1.794\pm0.031$ & $1.822\pm0.012$ & $+0.028$ & $-3.267\pm0.009$ & $-3.240\pm0.015$ & $+0.027$ \\
400 & $1.887\pm0.025$ & $1.844\pm0.007$ & $-0.043$ & $-3.086\pm0.014$ & $-3.070\pm0.011$ & $+0.016$ \\
\bottomrule
\end{tabular}
\end{table}

\section{Dependence on the amount of training data}
\label{app:data}

\begin{figure}[H]
\centering
\begin{tikzpicture}\node[anchor=south west,inner sep=0] (i) {\includegraphics[width=0.846\textwidth]{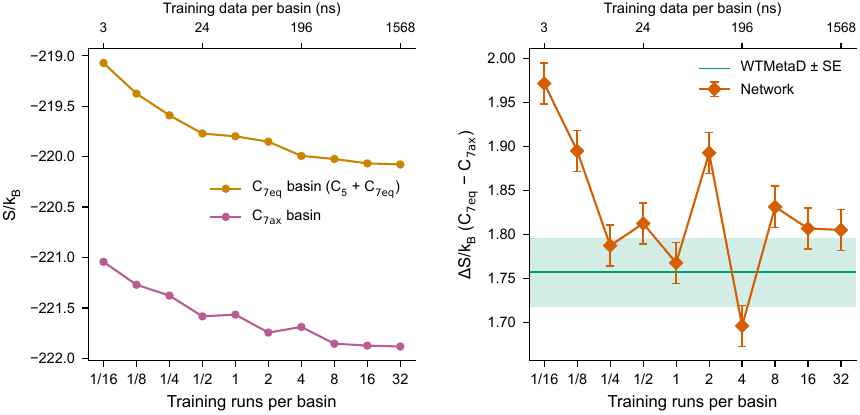}};
  \node[anchor=south west,inner sep=0,font=\sffamily\bfseries] at ([yshift=1pt]i.north west) {a};
  \node[anchor=south west,inner sep=0,font=\sffamily\bfseries] at ([xshift=0.435\textwidth,yshift=1pt]i.north west) {b};\end{tikzpicture}
\caption{Alanine dipeptide, amount of training data. (a) Network
entropy $S/k_B$ of each basin at 300\,K against the number of training runs per basin (runs 1--16, and 21--36 for 32 runs; 49\,ns each), with a
fixed validation set (runs 17--20); the values include the constant $C$ of Eq.~(\ref{eq:Sconf}), common to both basins. (b)
$\Delta S/k_B$ at 300\,K against the same training data; the shaded band is the WTMetaD mean $\pm$ standard error over
20 runs, and the bars, shown for scale, are the standard deviation over five seeds of the 16-run fits (Table~\ref{tab:aldp}). Top axes: training data per basin in ns.}
\label{fig:data}
\end{figure}

We trained the network on progressively larger subsets of the alanine dipeptide
trajectories at 300\,K, ranging from 1/16 of a single run (approximately 3\,ns,
3\,062 frames) to 32 runs per basin, with one network fit for each dataset size
(Fig.~\ref{fig:data}). The training data are drawn from runs 1--16 of each basin,
supplemented by runs 21--36 for the 32-run fit. The validation dataset is kept fixed
throughout, consisting of frames from runs 17--20, corresponding to approximately
196\,ns per basin before filtering out frames outside the basin. This ensures that
the estimates obtained for different dataset sizes are directly comparable, with
only the amount of training data changing.

The estimated entropy of each basin decreases as more training data are included, as expected for an upper bound that tightens as the network resolves more of the divergence, and changes little beyond eight runs (Fig.~\ref{fig:data}a). The reference entropy
difference is $\Delta S=1.757\,k_B$. Training on approximately 3, 6, and 12\,ns of
data per basin yields entropy differences of 1.97, 1.90, and 1.79\,$k_B$,
respectively. For training dataset sizes ranging from 1/8 of a run to four runs
per basin, $\Delta\hat S$ fluctuates between 1.70 and 1.90\,$k_B$
(Fig.~\ref{fig:data}b). Beyond this range, the estimate stabilizes, taking values
of 1.832, 1.807, and 1.805\,$k_B$ for 8, 16, and 32 runs per basin, respectively.
With fewer than approximately 100\,000 training frames per basin, the validation
objective decreases after reaching its maximum during training. In these cases,
checkpoint selection retains the network parameters corresponding to the highest
validation objective.

\end{document}